\documentclass[11pt, a4paper]{article}

\usepackage[utf8]{inputenc}
\usepackage[T1]{fontenc}
\usepackage{lmodern}
\usepackage[margin=1in]{geometry}
\usepackage{parskip}
\usepackage{hyperref}
\usepackage{amsmath}
\usepackage{amssymb}
\usepackage{booktabs}
\usepackage{graphicx}
\usepackage{float}
\usepackage{caption}

\hypersetup{
    colorlinks=true,
    linkcolor=blue,
    citecolor=blue,
    urlcolor=blue
}

\title{Competing Narratives in Construction Project Disputes:\\
Modelling Information Polarisation}

\author{
    Kingsley Ofori\\[5pt]
    \small University of Johannesburg, Johannesburg, South Africa\\
    \small \texttt{226315723@student.uj.ac.za}
}

\date{}

\begin{document}

\maketitle

\begin{abstract}
\noindent
Construction project disputes often arise because clients, contractors and consultants understand the same events differently. As they discuss these events with people who share similar views, their opinions can become stronger, making it difficult to reach an agreement. This study used computer simulations to examine how different opinions develop and change during construction disputes. It created a model of 150 individuals divided into three groups representing clients, contractors and consultants. The model examined three dispute issues and was tested through 30 simulation runs. The results showed that disagreement between individuals and groups initially decreased as people became more influenced by those around them. However, disagreement increased again when some individuals refused to change their views. The study also found that communication between people from different groups helped reduce differences in opinion. Increasing interaction between the groups and encouraging people to consider different viewpoints also reduced disagreement. These findings show that construction disputes are influenced not only by the issues being discussed but also by how people interact, share information and form opinions. The study highlights the importance of communication across different stakeholder groups in reducing misunderstandings and improving dispute resolution in construction projects.
\end{abstract}


\section{Introduction}

Construction projects bring together different organisations and professionals, including clients, contractors and consultants. These groups must work together to complete project activities, meet deadlines and manage costs. However, they often have different responsibilities, financial interests and expectations. This can lead to disagreements over issues such as project delays, cost overruns and changes in project scope. Previous construction management studies have linked these disputes to unclear contracts, incomplete designs, poor communication and delayed payments \cite{jaffar2011}. Several approaches, including partnering arrangements, dispute adjudication boards and relationship-based contracting, have been proposed to reduce such problems \cite{mohamed2014,odeh2002,silva2024}. However, an important question remains. Why do professionals who have access to the same project information sometimes develop completely different explanations of what happened and who should be held responsible? One possible explanation is that people do not interpret information in isolation. Their opinions are often influenced by the people they interact with, their professional relationships and the interests of the organisations they represent \cite{katz2017}. For example, when a construction project experiences delays, contractors may believe that late payments or client decisions caused the problem, while clients may blame poor contractor performance. Consultants may have a different understanding based on their design responsibilities and professional observations. As these groups discuss the situation mainly with people who share similar interests, their original opinions may become stronger. They may also become less willing to consider explanations from other groups. This can turn an ordinary disagreement into a situation where each group develops and defends its own version of events. Research on social relationships and group behaviour helps explain how these differences develop. Social identity theory suggests that people often feel more connected to groups they belong to and may view other groups less favourably, particularly when their interests conflict \cite{brown2000}. In construction projects, this may occur when clients, contractors and consultants face claims, financial losses or damage to their professional reputations. Under these conditions, individuals may defend their own organisations, place responsibility on others and become less willing to share information. Repeated interactions within these groups can strengthen existing opinions and make it difficult for individuals to accept alternative explanations. Disagreements can therefore continue even when the parties have access to the same project records and evidence. Computational social science provides a way to examine how these differences in opinion develop through social interactions. Opinion dynamics models use computer simulations to show how people's opinions change when they interact with others \cite{sirbu2016}. One approach is the bounded-confidence model, which assumes that people are more likely to accept opinions that are reasonably close to their own. Individuals may ignore views that differ too much from what they already believe. When people mainly interact with others who think like them, their opinions can become increasingly similar within their own groups but remain different from those of other groups \cite{kelley1970}. This process can produce disagreement and separation between groups. Some individuals may also refuse to change their opinions regardless of what others say. In construction projects, these individuals could include project directors, senior consultants or contractors who strongly defend their organisation's position during a dispute. Although these ideas are relevant to construction disputes, they have received limited attention in construction management research using computer-based social network models. Existing studies have mainly examined the causes, experiences and outcomes of construction disputes through interviews, case studies and statistical analysis. These approaches have provided useful information about why disputes occur, but they offer less explanation of how repeated interactions between project stakeholders influence the development of opposing opinions. Similarly, many social network simulation studies examine general social relationships or political opinions without considering the different responsibilities and interests found in construction projects. There is therefore a need for studies that connect construction dispute research with computer-based models of how people interact, exchange information and develop opinions. This study addresses this gap by modelling how competing opinions develop among clients, contractors and consultants during construction project disputes. It uses a computer-generated social network consisting of three stakeholder groups, with each group having different starting opinions about project-related disagreements. The model considers three common dispute issues: project delays, cost overruns and changes in project scope. It also considers the tendency of individuals to interact more frequently with members of their own groups, differences in their willingness to accept opposing opinions and the presence of individuals who strongly maintain their original positions. These interactions are used to examine how opinions change, how differences between stakeholder groups develop and whether communication across groups can reduce disagreement. The study also tests how changes in network connections and individual behaviour affect these outcomes. The main aim of this study is to develop and examine a computer-based model of competing opinions in construction project disputes. Specifically, it investigates how interactions between clients, contractors and consultants influence differences in their understanding of project disputes and the conditions that can increase or reduce these differences. The study uses a bounded-confidence model involving 150 simulated individuals divided into three stakeholder groups. Their interactions are examined over 200 simulation steps and 30 independent runs. Further tests investigate the effects of group-based interaction, willingness to consider different opinions and individuals who maintain fixed positions. The study contributes to construction management by explaining how opposing interpretations of project events can develop through social interactions. It also provides a computational approach for examining how communication between different stakeholder groups can help reduce disagreement during construction disputes.

\section{Data and Methods}

This study employs a computational, agent-based simulation design rather than an empirical dataset. This choice is both deliberate and theoretically grounded. The phenomenon of interest, the gradual emergence and possible stabilisation of competing dispute narratives across role-differentiated project communities, is a dynamic process that unfolds through repeated social interaction. Observational datasets of live construction disputes are rarely available in sufficient granularity; dispute records are typically retrospective, confidential, and captured only at formal milestones (e.g., claim submission, adjudication, arbitration), offering snapshots rather than continuous interactional trajectories. Moreover, ethical and commercial constraints prevent researchers from instrumenting real project teams to capture who spoke to whom, when, and how interpretations shifted after each exchange.

We therefore construct a synthetic but theoretically structured dataset in which every element corresponds to a documented feature of construction dispute settings. This follows established practice in computational social science, where simulation is used not to predict a specific empirical case, but to formalise mechanisms, explore parameter sensitivity, and generate testable propositions for subsequent empirical work. The data-generating process has four components: (i) a three-community stakeholder network, (ii) an initial opinion distribution reflecting role-based interpretive bias, (iii) an interaction protocol based on bounded-confidence updating, and (iv) stochastic and structural perturbations representing noise and stubborn actors. We describe each component below so that the study can be fully replicated.

\subsection{Stakeholder Network Construction}

We model the dispute system as an undirected graph $G = (V, E)$ with $|V| = N = 150$ agents partitioned into three communities: clients ($n_C = 45$, 30\%), contractors ($n_K = 60$, 40\%), and consultants ($n_S = 45$, 30\%). This composition reflects the typical numerical dominance of contractor personnel in project delivery teams while preserving a substantial, structurally distinct consulting role.

Edges are generated using a stochastic block model (SBM). For any pair of agents $(i,j)$, the probability of an edge is

\[
P(A_{ij} = 1) =
\begin{cases}
p_{\text{in}} = 0.18, & \text{if } c_i = c_j, \\
p_{\text{out}} = 0.02, & \text{if } c_i \neq c_j,
\end{cases}
\]

where $c_i \in \{C, K, S\}$ denotes agent $i$'s community. The ratio $p_{\text{in}} / p_{\text{out}} = 9$ encodes strong homophily: stakeholders interact disproportionately with colleagues who share their institutional role. This is theoretically justified by social identity theory and by empirical evidence that project actors communicate predominantly within organisational boundaries, particularly once a dispute becomes adversarial. Any isolated node is connected to a randomly selected same-community node to ensure every agent participates in at least one interaction.

\begin{table}[H]
\centering
\caption{Network and population parameters.}
\label{tab:network}
\begin{tabular}{@{}llll@{}}
\toprule
Parameter & Symbol & Value & Justification \\
\midrule
Total agents & $N$ & 150 & Sufficient for stable statistics \\
Community mix & $n_C, n_K, n_S$ & 45 / 60 / 45 & Contractor-heavy delivery teams \\
Within-community edge prob. & $p_{\text{in}}$ & 0.18 & Dense intra-role communication \\
Cross-community edge prob. & $p_{\text{out}}$ & 0.02 & Sparse boundary-spanning ties \\
Homophily ratio & $p_{\text{in}}/p_{\text{out}}$ & 9.0 & Strong but not absolute siloing \\
\bottomrule
\end{tabular}
\end{table}

\subsection{Dispute Issues and Initial Opinion Distributions}

Each agent holds a multi-dimensional opinion vector $\mathbf{x}_i(t) \in [0,1]^K$, where $K = 3$ represents three canonical dispute issues: delay, cost overrun, and scope change. Following construction dispute literature, these are the most frequent and consequential claim categories. Opinions are normalised so that 1 corresponds to full adoption of the contractor-favourable narrative and 0 to the client-favourable narrative, with 0.5 representing a neutral or shared-fault interpretation.

Initial opinions are drawn independently per issue from community-specific Beta distributions with a role-based bias term:

\[
x_{i,k}(0) = \operatorname{clip}\!\left(\operatorname{Beta}(a_{c_i}, b_{c_i}) + \beta_{c_i},\, 0,\, 1\right),
\]

where $a, b$ control dispersion and $\beta$ encodes directional interpretive bias. Table~\ref{tab:opinions} reports the parameters. Clients are biased toward the client narrative ($\beta = +0.15$) with moderately concentrated views ($a=4, b=2$); contractors mirror this with $\beta = -0.15$; consultants are centred ($\beta = 0$) and more dispersed ($a=2, b=2$), reflecting their intermediary, often contested, epistemic position.

\begin{table}[H]
\centering
\caption{Initial opinion parameters by community.}
\label{tab:opinions}
\begin{tabular}{@{}lllll@{}}
\toprule
Community & $a$ & $b$ & Bias $\beta$ & Interpretation \\
\midrule
Client & 4.0 & 2.0 & $+0.15$ & Client-favourable, concentrated \\
Contractor & 4.0 & 2.0 & $-0.15$ & Contractor-favourable, concentrated \\
Consultant & 2.0 & 2.0 & $0.00$ & Centred, high dispersion \\
\bottomrule
\end{tabular}
\end{table}

\subsection{Bounded-Confidence Opinion Dynamics}

At each discrete step $t = 1, \dots, T$ ($T=200$), agents are visited in random order. When agent $i$ is activated, it selects one neighbour $j$ uniformly at random from its adjacency list. The pair updates only if their opinion distance falls within the confidence threshold $\varepsilon$. We define distance as the normalised Euclidean distance across issues:

\[
d_{ij}(t) = \frac{\|\mathbf{x}_i(t) - \mathbf{x}_j(t)\|_2}{\sqrt{K}}.
\]

If $d_{ij}(t) < \varepsilon$, the Deffuant--Weisbuch update applies:

\[
\mathbf{x}_i(t^+) = \mathbf{x}_i(t) + \mu \left(\mathbf{x}_j(t) - \mathbf{x}_i(t)\right),
\]
\[
\mathbf{x}_j(t^+) = \mathbf{x}_j(t) + \mu \left(\mathbf{x}_i(t) - \mathbf{x}_j(t)\right),
\]

where $\mu \in (0, 0.5]$ is the convergence rate. If $d_{ij}(t) \ge \varepsilon$, no update occurs. This mechanism captures the empirically observed reluctance of disputing parties to entertain interpretations they perceive as too distant from their own.

Following pairwise updates, two perturbations are applied. First, a fraction $s = 0.05$ of agents are designated \emph{stubborn} prior to the simulation and retain an anchor to their initial position:

\[
\mathbf{x}_i(t) \leftarrow \sigma \mathbf{x}_i(0) + (1-\sigma)\mathbf{x}_i(t), \quad i \in \mathcal{S},
\]

with stubborn strength $\sigma = 0.9$. This represents project directors, lead consultants, or legal advisers whose public positions remain fixed and anchor their community's narrative. Second, Gaussian noise $\boldsymbol{\eta}_i(t) \sim \mathcal{N}(\mathbf{0}, \sigma_{\text{noise}}^2 \mathbf{I}_K)$ with $\sigma_{\text{noise}} = 0.015$ is added to all agents, reflecting imperfect recall, new evidence, and exogenous signals. Opinions are clipped to $[0,1]$. The full trajectory $\{\mathbf{x}_i(t)\}_{t=0}^{T}$ is retained for analysis.

\begin{table}[H]
\centering
\caption{Dynamics parameters.}
\label{tab:dynamics}
\begin{tabular}{@{}llll@{}}
\toprule
Parameter & Symbol & Value & Justification \\
\midrule
Confidence threshold & $\varepsilon$ & 0.28 & Moderate openness \\
Convergence rate & $\mu$ & 0.35 & Gradual belief adjustment \\
Noise std.\ dev. & $\sigma_{\text{noise}}$ & 0.015 & Small exogenous perturbation \\
Stubborn fraction & $s$ & 0.05 & Small anchor subset \\
Stubborn strength & $\sigma$ & 0.90 & Strong anchoring \\
Steps & $T$ & 200 & Sufficient for plateau \\
Monte Carlo runs & $R$ & 30 & Stable ensemble statistics \\
\bottomrule
\end{tabular}
\end{table}

\subsection{Metrics and Statistical Analysis}

We quantify narrative dynamics using three complementary metrics computed at every step and averaged across Monte Carlo runs. First, an Esteban--Ray-style \textbf{polarisation index}:

\[
P(t) = \frac{1}{N^2}\sum_{i=1}^{N}\sum_{j=1}^{N} |\bar{x}_i(t)-\bar{x}_j(t)|\, w_{ij}(t),
\]

where $\bar{x}_i(t) = \frac{1}{K}\sum_k x_{i,k}(t)$ and $w_{ij}(t) = \bar{x}_i\bar{x}_j + (1-\bar{x}_i)(1-\bar{x}_j)$ weights extremes more heavily, normalised to $[0,1]$. Second, the \textbf{inter-community narrative gap}, defined as the mean pairwise Euclidean distance between community-mean opinion vectors:

\[
G(t) = \frac{1}{\binom{3}{2}} \sum_{a<b} \left\| \bar{\mathbf{x}}_a(t) - \bar{\mathbf{x}}_b(t) \right\|_2.
\]

Third, the \textbf{cross-cutting fraction}, the proportion of agents closer to a rival community's mean narrative than to their own:

\[
C(t) = \frac{1}{N}\sum_{i=1}^{N} \mathbb{I}\!\left[\min_{c \neq c_i}\|\mathbf{x}_i(t)-\bar{\mathbf{x}}_c(t)\|_2 < \|\mathbf{x}_i(t)-\bar{\mathbf{x}}_{c_i}(t)\|_2\right].
\]

To test whether narrative dynamics differ systematically from initial conditions, we apply paired $t$-tests comparing step 0 and step $T$ across the 30 runs, reporting Cohen's $d$ for effect size. Finally, we conduct sensitivity sweeps over cross-community connectivity $p_{\text{out}} \in \{0.01,0.02,0.05,0.10,0.18\}$, confidence threshold $\varepsilon \in \{0.15,0.20,0.28,0.35,0.50\}$, and stubborn fraction $s \in \{0.00,0.05,0.10,0.20\}$, with 8 replicate runs per parameter value and $T=120$ steps for tractability. All simulations use fixed random seeds (42--71 for the main ensemble; 42--49 for sweeps), and the complete code, configuration, and generated datasets are provided as supplementary material to ensure full reproducibility.

\section{Results}

\subsection{Aggregate Narrative Dynamics}

Across the 30 Monte Carlo runs ($N = 150$, $K = 3$, $T = 200$), both polarisation and inter-community narrative gap declined sharply during the early interaction phase before stabilising at lower levels. Initial polarisation averaged $0.1217$ (SD $= 0.0020$) at step 0 and fell to $0.0461$ (SD $= 0.0159$) by step 200, a mean reduction of $0.0756$. Initial narrative gap averaged $0.3616$ (SD $= 0.0229$) and fell to $0.0571$ (SD $= 0.0161$), a mean reduction of $0.3045$. By contrast, the cross-cutting fraction \emph{increased} from $0.3560$ (SD $= 0.0349$) at step 0 to $0.4236$ (SD $= 0.0852$) at step 200, an increase of $0.0676$. Paired $t$-tests across runs confirm that all three changes are statistically significant (Table~\ref{tab:paired}).

\begin{table}[H]
\centering
\caption{Paired comparison of initial (step 0) and final (step 200) narrative metrics across 30 Monte Carlo runs.}
\label{tab:paired}
\begin{tabular}{@{}lcccccc@{}}
\toprule
Metric & Initial & Final & $\Delta$ & $d$ & $t$ & $p$ \\
\midrule
Polarisation & 0.1217 (0.0020) & 0.0461 (0.0159) & $-0.0756$ & $-4.69$ & $-25.69$ & $1.68\!\times\!10^{-21}$ \\
Narrative gap & 0.3616 (0.0229) & 0.0571 (0.0161) & $-0.3045$ & $-11.32$ & $-62.01$ & $2.21\!\times\!10^{-32}$ \\
Cross-cutting & 0.3560 (0.0349) & 0.4236 (0.0852) & $+0.0676$ & $0.76$ & $4.18$ & $2.46\!\times\!10^{-4}$ \\
\bottomrule
\end{tabular}
\end{table}

\subsection{Temporal Trajectories}

\begin{figure}[H]
\centering
\includegraphics[width=0.9\textwidth]{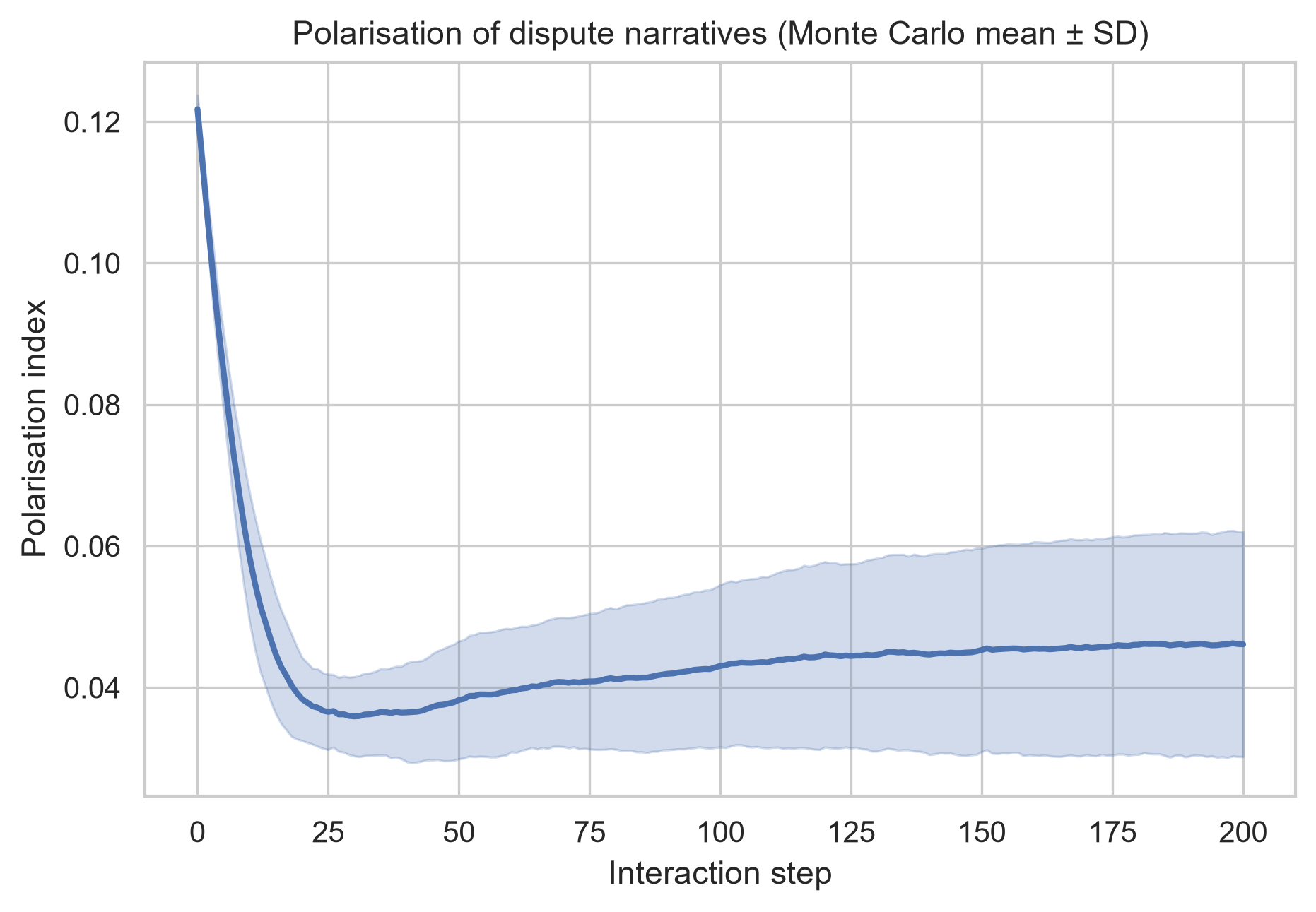}
\caption{Ensemble polarisation trajectory over 200 steps (mean $\pm$ SD across 30 Monte Carlo runs).}
\label{fig:polarisation}
\end{figure}

\begin{figure}[H]
\centering
\includegraphics[width=0.9\textwidth]{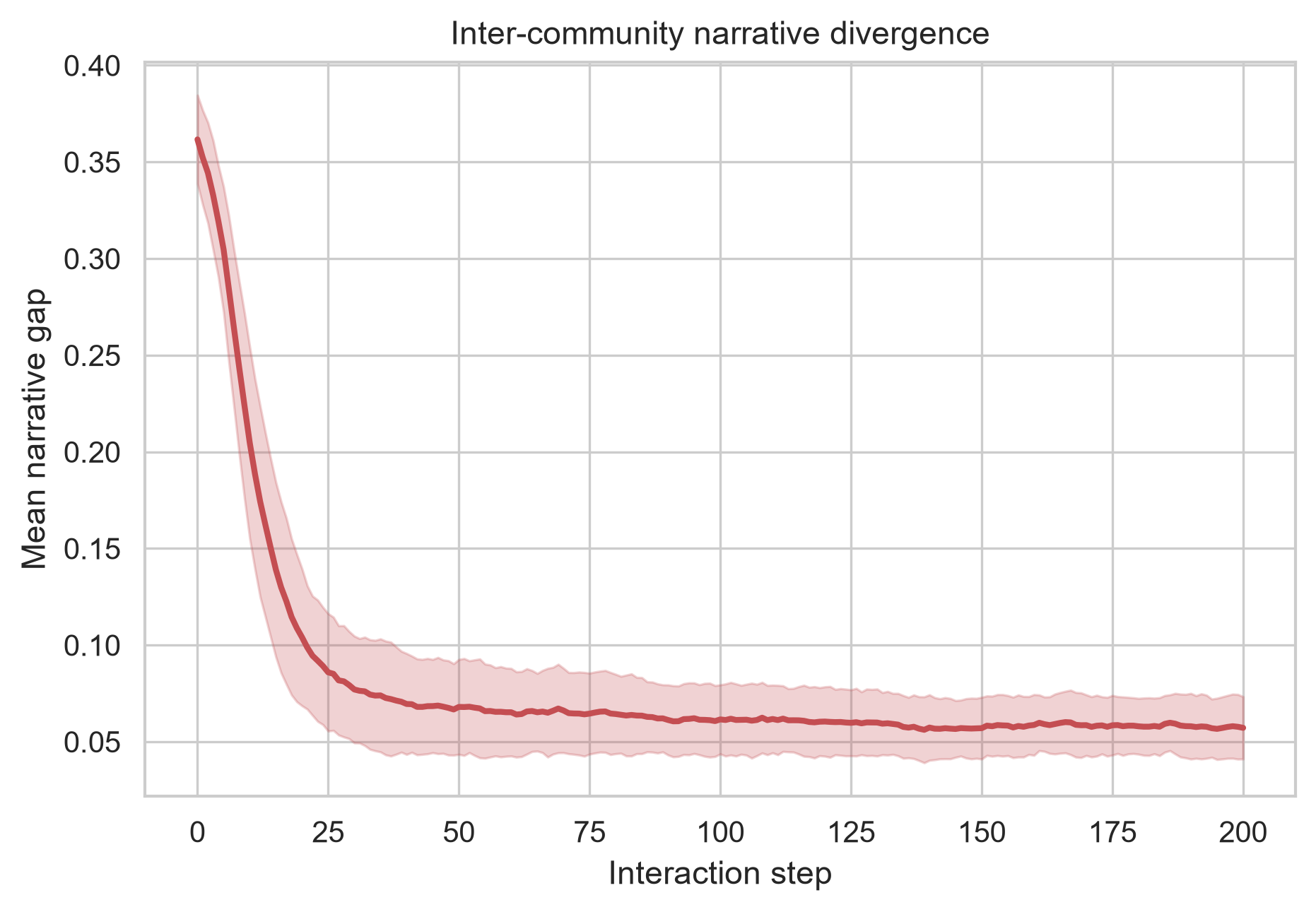}
\caption{Inter-community narrative gap trajectory over 200 steps (mean $\pm$ SD across 30 Monte Carlo runs).}
\label{fig:gap}
\end{figure}

\begin{figure}[H]
\centering
\includegraphics[width=0.9\textwidth]{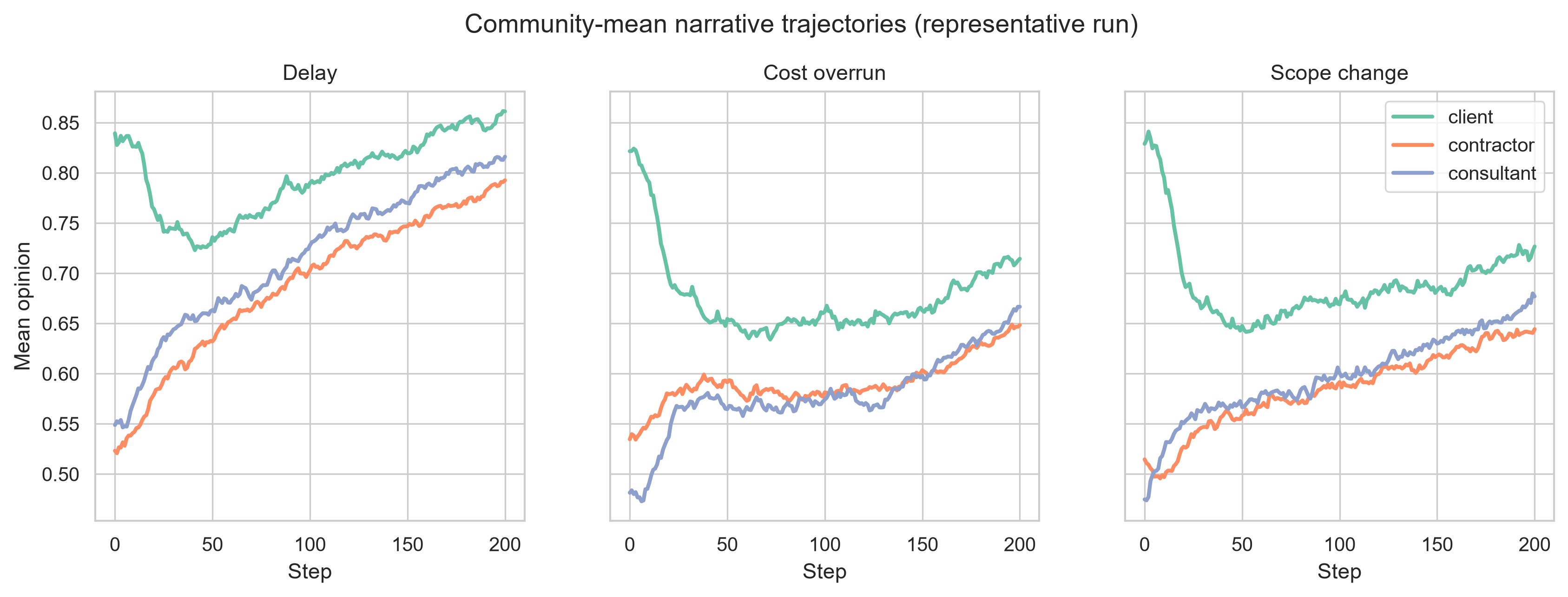}
\caption{Community-mean opinion trajectories by issue for a representative run.}
\label{fig:community}
\end{figure}

\begin{figure}[H]
\centering
\includegraphics[width=0.9\textwidth]{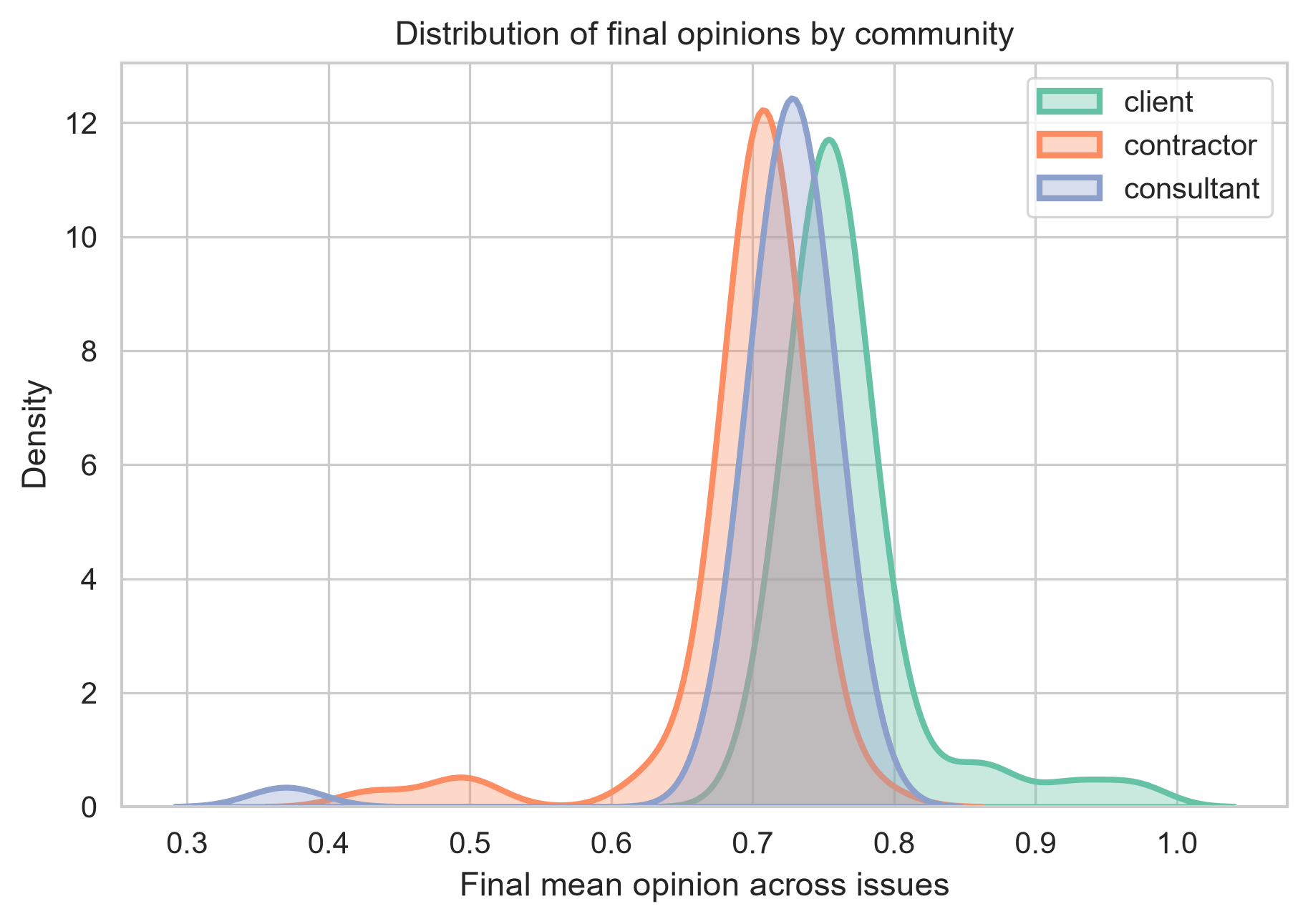}
\caption{Distribution of final mean opinions across issues by community.}
\label{fig:dist}
\end{figure}

\begin{figure}[H]
\centering
\includegraphics[width=0.9\textwidth]{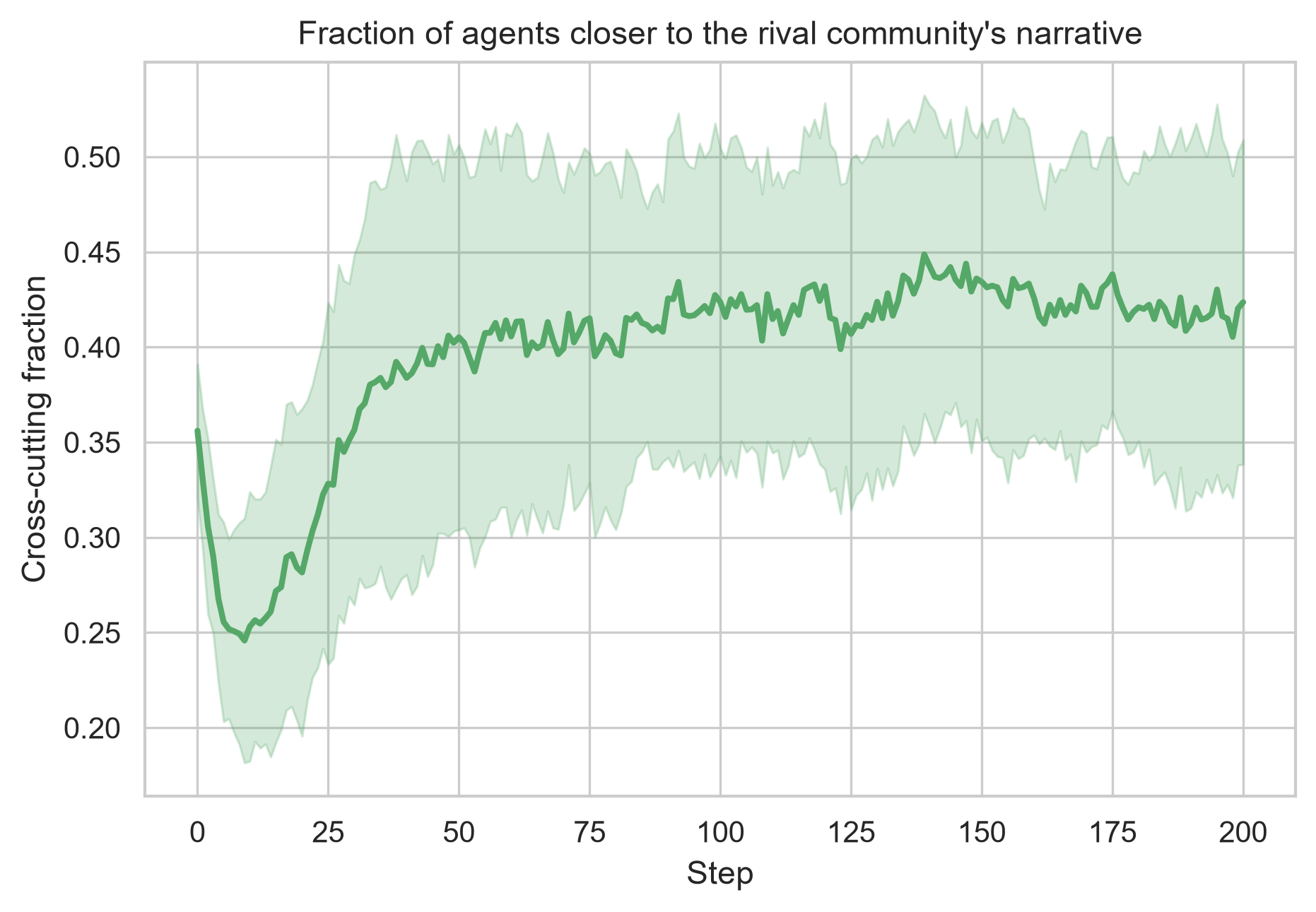}
\caption{Cross-cutting fraction trajectory over 200 steps (mean $\pm$ SD across 30 Monte Carlo runs).}
\label{fig:crosscut}
\end{figure}

The ensemble polarisation trajectory (Figure~\ref{fig:polarisation}) shows a steep decline from $0.1217$ at step 0 to a minimum of approximately $0.036$ around step 25--30, followed by a gradual rebound and stabilisation near $0.046$--$0.047$ between steps 100 and 200. The inter-run standard deviation widens over time, from under $0.01$ during the early decline to approximately $0.016$ at step 200, indicating growing between-run heterogeneity in long-run outcomes. The narrative gap trajectory (Figure~\ref{fig:gap}) declines monotonically and steeply from $0.3616$ to approximately $0.07$ by step 50, then converges slowly to $0.0571$ at step 200, with a narrowing and then stable inter-run band. Community-mean trajectories for a representative run (Figure~\ref{fig:community}) show distinct issue-level patterns. On delay, the client community begins near $0.84$ and declines to approximately $0.72$ around step 40 before recovering to approximately $0.86$ by step 200; contractor and consultant communities rise from approximately $0.52$ and $0.55$ to approximately $0.79$ and $0.81$, respectively. On cost overrun, clients fall from $0.82$ to a trough of approximately $0.64$ near step 60 and recover to $0.71$, while contractors and consultants rise from $0.54$ and $0.48$ to $0.65$ and $0.67$. On scope change, clients decline from $0.84$ to $0.64$ near step 50 and recover to $0.72$, while contractors and consultants rise from approximately $0.51$ and $0.48$ to $0.64$ and $0.68$. Across all three issues, the consultant trajectory tracks the contractor trajectory more closely than the client trajectory after step 50. The distribution of final mean opinions across issues (Figure~\ref{fig:dist}) shows three overlapping but distinguishable community kernels centred at approximately $0.70$ (contractor), $0.73$ (consultant), and $0.76$ (client), with left-hand tails for contractor and consultant communities extending toward $0.35$--$0.55$ and a right-hand tail for the client community extending toward $0.90$--$1.00$. The cross-cutting fraction trajectory (Figure~\ref{fig:crosscut}) shows an initial decline from $0.356$ to a minimum of approximately $0.25$ around step 10, followed by a sustained rise to approximately $0.42$--$0.43$ from step 75 onward, where it fluctuates within a band of roughly $0.40$--$0.45$.

\subsection{Sensitivity Analyses}

\begin{figure}[H]
\centering
\includegraphics[width=0.9\textwidth]{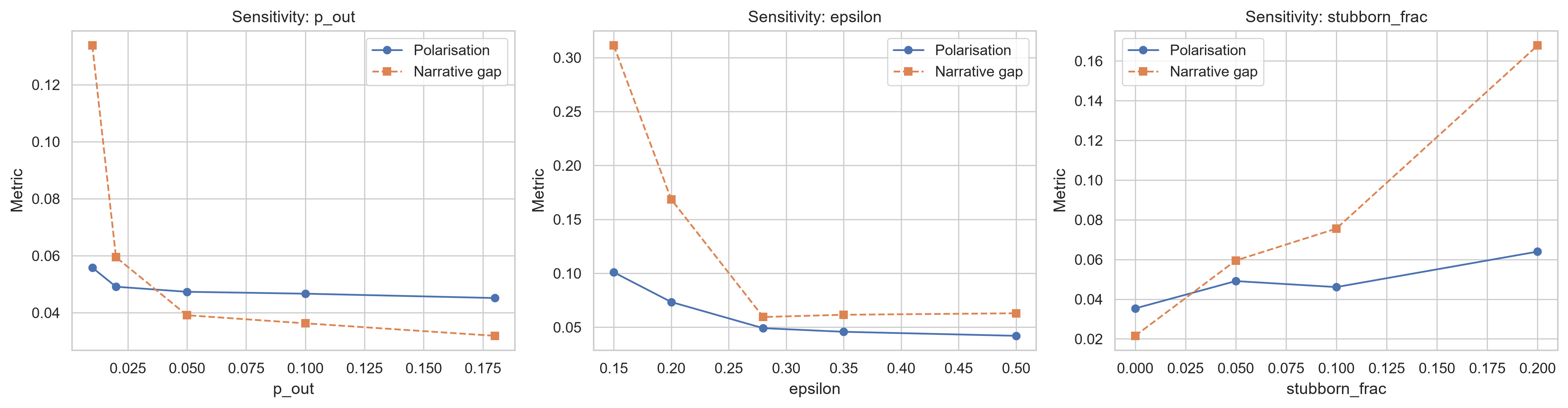}
\caption{Sensitivity of final metrics to $p_{\text{out}}$, $\varepsilon$, and stubborn fraction.}
\label{fig:sensitivity}
\end{figure}

Sensitivity sweeps across $p_{\text{out}}$, $\varepsilon$, and stubborn fraction are reported in Table~\ref{tab:sensitivity} and visualised in Figure~\ref{fig:sensitivity}.

\begin{table}[H]
\centering
\caption{Sensitivity of final polarisation, narrative gap, and cross-cutting fraction to network and dynamics parameters (8 replicate runs per value, $T = 120$).}
\label{tab:sensitivity}
\begin{tabular}{@{}lllll@{}}
\toprule
Sweep & Value & Polarisation (SD) & Narrative Gap & Cross-Cutting \\
\midrule
$p_{\text{out}}$ & 0.01 & 0.0558 (0.0213) & 0.1337 & 0.2533 \\
$p_{\text{out}}$ & 0.02 & 0.0491 (0.0140) & 0.0595 & 0.4500 \\
$p_{\text{out}}$ & 0.05 & 0.0473 (0.0132) & 0.0391 & 0.5675 \\
$p_{\text{out}}$ & 0.10 & 0.0467 (0.0151) & 0.0363 & 0.6092 \\
$p_{\text{out}}$ & 0.18 & 0.0451 (0.0148) & 0.0319 & 0.6333 \\
$\varepsilon$ & 0.15 & 0.1009 (0.0115) & 0.3111 & 0.3408 \\
$\varepsilon$ & 0.20 & 0.0734 (0.0244) & 0.1685 & 0.4733 \\
$\varepsilon$ & 0.28 & 0.0491 (0.0140) & 0.0595 & 0.4500 \\
$\varepsilon$ & 0.35 & 0.0458 (0.0112) & 0.0615 & 0.3842 \\
$\varepsilon$ & 0.50 & 0.0420 (0.0081) & 0.0629 & 0.3733 \\
Stubborn & 0.00 & 0.0353 (0.0090) & 0.0215 & 0.5600 \\
Stubborn & 0.05 & 0.0491 (0.0140) & 0.0595 & 0.4500 \\
Stubborn & 0.10 & 0.0461 (0.0091) & 0.0756 & 0.4358 \\
Stubborn & 0.20 & 0.0639 (0.0066) & 0.1678 & 0.3142 \\
\bottomrule
\end{tabular}
\end{table}

Increasing cross-community connectivity $p_{\text{out}}$ from $0.01$ to $0.18$ reduced narrative gap from $0.1337$ to $0.0319$, reduced polarisation modestly from $0.0558$ to $0.0451$, and increased the cross-cutting fraction from $0.2533$ to $0.6333$. Increasing the confidence threshold $\varepsilon$ from $0.15$ to $0.50$ reduced polarisation from $0.1009$ to $0.0420$ and narrative gap from $0.3111$ to $0.0629$; the cross-cutting fraction peaked at $\varepsilon = 0.20$ ($0.4733$) and declined to $0.3733$ at $\varepsilon = 0.50$. Increasing the stubborn fraction from $0.00$ to $0.20$ increased polarisation from $0.0353$ to $0.0639$ and narrative gap from $0.0215$ to $0.1678$, while reducing the cross-cutting fraction from $0.5600$ to $0.3142$.

\section{Discussion}

Our results show that bounded-confidence interaction on a homophilous three-community network produces a sharp early reduction in both polarisation and inter-community narrative gap, followed by a partial rebound and stabilisation. This pattern aligns with the classical Deffuant--Weisbuch finding that local consensus emerges within confidence bounds while global consensus remains incomplete when interaction is sparse across communities \cite{li2013,flache2017}. The rebound after step 25 is consistent with the observation that stubborn agents and stochastic perturbation prevent full convergence in bounded-confidence systems \cite{baccelli2014}. In construction terms, early interactions produce temporary interpretive alignment, but anchor actors and ongoing noise sustain a residual narrative gap. The substantial narrowing of the narrative gap from $0.3616$ to $0.0571$ is consistent with social identity and intergroup contact arguments: repeated exposure to rival interpretations, even under homophilous interaction, can reduce perceived distance \cite{dokshin2026}. However, the accompanying increase in cross-cutting fraction from $0.356$ to $0.424$ indicates that a growing share of agents shifted closer to a rival community's mean narrative. This is not necessarily consensus; it is consistent with the ``moderate-but-shifted'' outcome documented in bounded-confidence literature, where agents converge toward local attractors rather than a global mean \cite{flache2017}. The representative-run trajectories show that consultants track contractors more closely than clients after mid-run, echoing empirical findings that consultants occupy a boundary-spanning position and may be pulled toward the party with greater operational influence \cite{kislov2017}. Sensitivity results clarify the structural conditions for narrative divergence. Higher cross-community connectivity $p_{\text{out}}$ reduced narrative gap and increased cross-cutting fraction, consistent with the well-established result that weak ties and boundary-spanning bridges reduce polarisation \cite{chua2020}. The decline in gap at larger $\varepsilon$ mirrors the bounded-confidence prediction that wider confidence thresholds permit cross-community influence and reduce fragmentation \cite{hegselmann2005}. The strong effect of stubborn fraction, increasing polarisation and gap while reducing cross-cutting, is consistent with evidence that committed minorities can anchor group positions and resist convergence \cite{levine2012}. In construction disputes, this corresponds to project directors, lead consultants, or legal advisers whose fixed positions sustain adversarial narratives. These findings offer three theoretical contributions. First, they formalise the intuition from construction dispute literature that disputes are not merely structural but socially mediated: the same project facts can generate opposing narratives when interpretation evolves through homophilous interaction \cite{anagnostopoulos2014,mitropoulos2001}. Second, they identify boundary-spanning connectivity and confidence openness as levers for reducing polarisation, aligning with relational contracting and partnering literature that emphasises early joint problem-solving \cite{loosemore1999}. Third, they highlight the role of stubborn anchors as a mechanism sustaining narrative divergence, suggesting that interventions targeting only information exchange may be insufficient if anchor actors remain fixed. The study has limitations. The network is synthetic and stylised; real construction dispute networks involve temporal, multiplex, and contractual ties not captured here. The model also treats issues as independent dimensions without explicit trade-offs or bargaining, and stubborn agents are exogenous rather than strategically chosen. Future work could incorporate temporal network rewiring, issue coupling, and endogenous stubbornness, and validate model predictions against documented dispute cases. Nevertheless, the results provide a reproducible, mechanistic account of how competing dispute narratives form and persist, and offer a foundation for designing boundary-spanning interventions in construction project disputes.

\section{Conclusion}

This study set out to formalise how contractors, clients, and consultants develop opposing interpretations of the same construction project dispute through repeated like-minded interaction. By modelling dispute narratives as multi-dimensional opinions evolving on a homophilous three-community network under bounded-confidence dynamics, the study moved beyond static accounts of dispute causation toward a mechanistic account of narrative formation. The findings confirm that competing narratives are not simply reflections of divergent commercial interests, but emergent products of interaction structure: local alignment occurs rapidly, yet persistent anchoring and stochastic perturbation prevent full convergence, leaving a stable residual divergence between communities. The methodological contribution is a transferable, reproducible simulation framework that bridges construction management scholarship with computational social science. Unlike qualitative case studies that richly describe dispute content, this framework specifies the interactional rules through which shared project information becomes polarised, and it permits systematic exploration of structural conditions---cross-community connectivity, confidence openness, and stubbornness---that empirical research cannot manipulate directly. The framework is intentionally modular: network topology, issue dimensionality, and agent behaviour can be varied without redesigning the model, making it adaptable to other project-based inter-organisational disputes such as infrastructure megaprojects, public-private partnerships, and joint-venture delivery arrangements. Practically, the study carries an implication that complements existing dispute avoidance advice. Information-sharing interventions alone are unlikely to eliminate narrative divergence if boundary-spanning ties remain sparse and if anchor actors hold fixed public positions. Instead, dispute management should prioritise creating sustained cross-community interaction pathways and engaging anchor actors early, before positions crystallise into community narratives. Such interventions are consistent with relational contracting principles but acquire sharper justification when understood as targeting the structural conditions under which polarisation stabilises. Future research should extend the framework toward empirical calibration using dispute records, incorporate temporal network dynamics and issue coupling, and examine how institutional mechanisms---such as adjudication, mediation, and joint risk registers---alter the interaction rules that generate or moderate competing narratives.


\end{document}